\documentclass[11pt,a4paper]{article}

\usepackage[T1]{fontenc}
\usepackage[utf8]{inputenc} 
\usepackage{graphicx}
\usepackage{amsmath,amssymb}
\usepackage{cite}
\usepackage[colorlinks=true,linkcolor=blue,citecolor=blue,urlcolor=blue]{hyperref}
\usepackage{orcidlink}
\usepackage{QCDEX2026}

\newcommand{\nn}{\nonumber}
\newcommand{\be}{\begin{equation}}
\newcommand{\ee}{\end{equation}}
\newcommand{\bea}{\begin{eqnarray}}
\newcommand{\eea}{\end{eqnarray}}

\newcommand{\fb}{\mathfrak{b}}

\newcommand{\fg}{\mathfrak{g}}

\newcommand{\fz}{\mathfrak{z}}

\newcommand{\fG}{\mathfrak{G}}

\newcommand{\cA}{{\cal A}}

\newcommand{\cS}{{\cal S}}
\newcommand{\cV}{{\cal V}}

\newcommand{\cX}{{\cal X}}

\begin{document}

\noindent\includegraphics[width=0.4\textwidth]{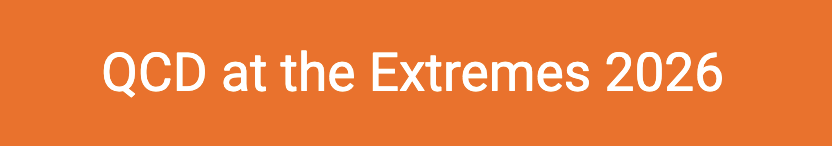}\par
\vspace{0.6em}
\begin{center}
  {\LARGE\bfseries Running coupling and beta-function \\ for holographic QCD models \par}
  \vspace{0.8em}
  {\large
    Pavel Slepov$^{1,*}$\orcidlink{0000-0002-3467-0534} \par}
  \vspace{0.5em}
  {\small
    $^{1}$Steklov Mathematical Institute, Russian Academy of
  Sciences, \\ Gubkina str. 8, 119991, Moscow, Russia\par}
  \vspace{0.35em}
  {\small $^{*}$Corresponding author: \href{mailto:slepov@mi-ras.ru}{slepov@mi-ras.ru}\par}
  \vspace{0.35em}
  {\small\itshape refereed by the conveners of QCDEX2026
  \par}
\end{center}
\vspace{0.5em}

\begin{abstract}
The running coupling constant and beta-function are investigated within holographic QCD models for light and heavy quarks. These holographic models are based on the Einstein–dilaton–Maxwell action and incorporate nonzero temperature, chemical potential, and magnetic field. The boundary conditions for the dilaton field ensure, on the one hand, agreement with lattice QCD results for the string tension at zero chemical potential and, on the other hand, allow one to examine the influence of the model's thermodynamic characteristics on the running coupling constant and to reproduce its behavior across different regions of the QCD phase diagram, particularly near phase transitions. It is shown that near a first-order phase transition the coupling constant exhibits a discontinuity whose magnitude depends on the temperature, chemical potential, and magnetic field, as well as on the energy scale of the theory. 
\end{abstract}


\section{Introduction}

The running coupling constant is related to the $\beta$-function via the renormalization group (RG) flow \cite{BogSchirkov,Wilson:1973jj,ModernTextBook}: the $\beta$-function of a theory describes how the coupling constants of a physical system depend on the energy scale. Holographic duality establishes a correspondence between strongly coupled field theories and weakly coupled gravitational theories \cite{Maldacena:1997re,Casalderrey-Solana:2011dxg,Arefeva:2014kyw}. The running coupling in holographic models was studied extensively in \cite{Gursoy:2007cb, Gursoy:2007er} in the context of QCD applications.\\

Investigating the QCD phase diagram in the (temperature, chemical potential) plane is a challenging and important problem in high energy physics. Besides its fundamental interest, it has important implications for the early evolution of the Universe and for the interior of compact stellar objects. One of the goals of the experiments at LHC, RHIC, FAIR, HIAF and NICA is to study the phase structure of strongly interacting matter under extreme conditions. Standard theoretical methods of QCD, such as perturbation theory, fail in the strongly coupled regime. Lattice calculations suffer from the sign problem at non-zero chemical potential and, at their current level, cannot provide adequate information. Therefore, describing the strongly coupled quark-gluon plasma produced in heavy ion collisions requires a non-perturbative approach \cite{Casalderrey-Solana:2011dxg, Arefeva:2014kyw}.\\

\begin{figure}[t!]
  \centering
\includegraphics[scale=0.46]{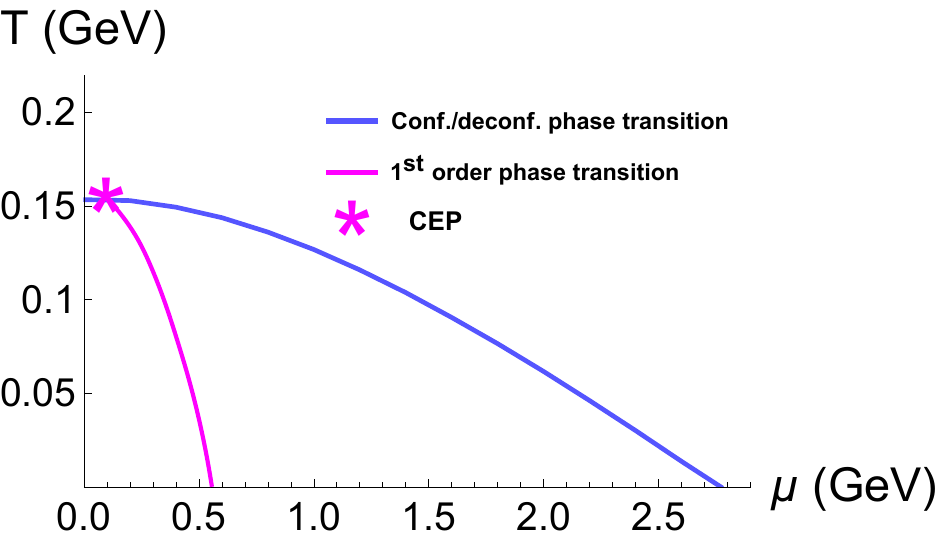} 
\quad\includegraphics[scale=0.51]{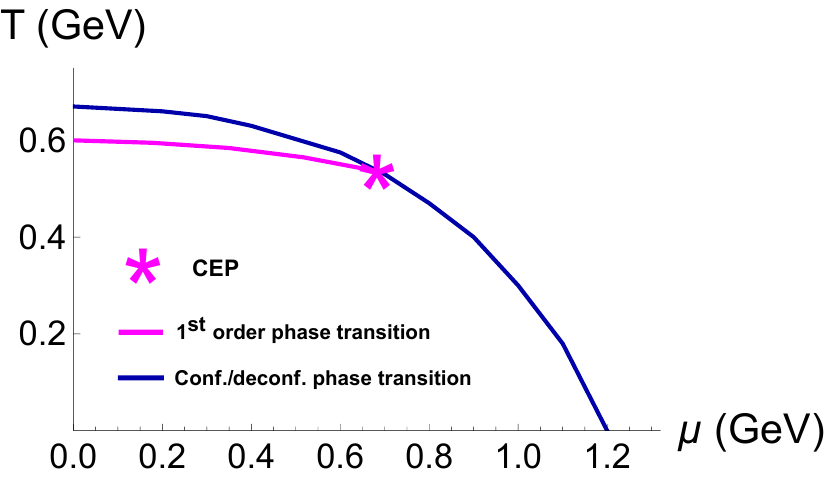}
\\
  A\hspace{200pt}B\\
\caption{Phase structure (A) for light  and (B) for heavy quarks model. The magenta star shows the critical end point (CEP). 
  }
 \label{Fig:PD-LH-HQ-paint}
\end{figure}

The structure of the QCD phase diagram is expected to depend essentially on the quark masses. In particular, lattice calculations \cite{Brown:1990ev, Philipsen:2016hkv} suggest that the QCD phase diagrams have the form shown in Fig.\,\ref{Fig:PD-LH-HQ-paint}. For the light quark model, the hadronic phase is bounded from above mainly by the first-order phase transition line (magenta line in Fig.\,\ref{Fig:PD-LH-HQ-paint}A). For the heavy quark model, it is bounded both by the first-order phase transition line (magenta line in Fig.\,\ref{Fig:PD-LH-HQ-paint}B) and by the line separating the confinement and deconfinement phases (blue line in Fig.\,\ref{Fig:PD-LH-HQ-paint}). These plots show an essential difference between light and heavy quarks.\\

The holographic QCD models constructed in \cite{Yang:2015aia,Arefeva:2018hyo, Li:2017tdz, Arefeva:2020byn} reproduce the phase diagram features for heavy and light quarks at small chemical potential and predict new phenomena at finite chemical potential, in particular, the locations of the critical end points (CEP), i.e. the end points of the first-order phase transition lines. The goal of this paper is to study the behavior of the running coupling $\alpha$ in different phases, namely the quark confinement phases (hadronic and quarkyonic) and the quark-gluon plasma phase, as well as near the critical lines.\\

\section{Holographic models for heavy and light quarks}

We consider bottom-up holographic model based on Einstein-dilaton-Maxwell action. 
The 5-dimensional action  in the Einstein frame  has the following form \cite{Arefeva:2022avn}
\begin{gather}
  {\cS} = \int \cfrac{d^5x \, \sqrt{-g}}{16\pi G_5} \left[
    R - \cfrac{f_1(\varphi)}{4} \ F_{(1)}^2
    - \cfrac{f_2(\varphi)}{4} \ F_{(2)}^2
    - \cfrac{f_B(\varphi)}{4} \ F_{(B)}^2
    - \cfrac{\partial_{M} \varphi \partial^{M} \varphi}{2}
    - {\cal V}(\varphi) \right]. \label{eq:2.01}
\end{gather}
Here we use the ansatz, where the non-zero components of the
electro-magnetic field and the field strengths are
\begin{gather}
  A_{M}^{(1)} = A_t (z) \delta_M^0, \quad
  F_{y_1 y_2}^{(2)} = q, \quad
  F_{x y_1}^{(B)} = q_B. \label{eq:2.02}
\end{gather}
In the action \eqref{eq:2.01} $R$ is Ricci scalar, $\varphi = \varphi(z)$ is the scalar field,
$f_1(\varphi)$, $f_2(\varphi)$ and $f_B(\varphi)$ are the coupling functions
associated with the Maxwell fields $A_{M}^{(1)}$, $F_{MN}^{(2)}$ and
$F_{MN}^{(B)}$ correspondingly, $q$ and $q_B$ are constants and
${\cal V}(\varphi)$ is the scalar field potential. Here we use the so-called potential reconstruction method and find the dilaton field potential from EOMs. The inverse problem  for light and heavy quarks models was considered in \cite{Arefeva:2026wpj}.

We use the following ansatz  for metric \cite{Arefeva:2022avn}:
\begin{gather}
  ds^2 = \cfrac{L^2 \, \fb(z)}{z^2} \left[
    - \, g(z) dt^2 + dx^2 
    + \left( \cfrac{z}{L} \right)^{2-\frac{2}{\nu}} \!\! dy_1^2
    + e^{c_B z^2} \left( \cfrac{z}{L} \right)^{2-\frac{2}{\nu}} \!\!
    dy_2^2
    + \cfrac{dz^2}{g(z)} \right], \label{eq:2.03} \\
  \fb(z) = e^{2{\cA}(z)}. \label{eq:2.04}
\end{gather}

Here parameters $\nu$ and $c_B$ have the same meaning as in
\cite{Arefeva:2020vae}. The primary anisotropy parameter $\nu$
describes non-equivalence between longitudinal and transversal
directions. The isotropic case corresponds to $\nu=1$ , while $\nu =
4.5$ reproduces the multiplicity of the charged particles production
\cite{Arefeva:2014vjl}. 

We call $c_B$ the magnetic field parameter. It describes the magnetic field that arises in non-central heavy-ion collisions, and the square of the external magnetic field ${\cal B}$ is proportional to $-c_B$
\cite{Bohra:2019ebj}, $c_B \leq 0$ in all our
calculations. 
Our model has two independent parameters, $c_B$ and $q_B$, which enter the metric \eqref{eq:2.03} and the action \eqref{eq:2.01}, respectively. The metric ansatz \eqref{eq:2.03} also contains the blackening function
$g(z)$, which is crucial for obtaining the temperature and entropy of the black hole.
The EOMs are:
\bea
 &&-\nabla_M \nabla^M \varphi+{\cal V}'(\varphi)+ \sum _{i=1,2,B}\cfrac{f_i'(\varphi)}{4} \ F_{(i)}^2=0, \quad M,N=0,1...4 \\
 && \partial _M(\sqrt{-g}\,f_i\, F_{(i)}^{MN})=0\qquad {\mbox {no summation on $i$}},\qquad i=1,2,B,  \\ \, 
&& R_{MN}-\frac{1}{2}g_{MN}R =T_{MN},  \eea 

where
\bea
T_{MN} &=&  \sum_{i=1,2,B,} T^{(A_{(i)})}_{MN} + T^{(\varphi)}_{MN},  \\
T_{MN}^{(\varphi)}&=&\frac12(\partial _M\varphi\partial_N\varphi-\frac12 g_{MN}\partial _K\varphi\partial^K\varphi)-\frac12 g_{MN}{\cal V}(\varphi),  \\
T_{MN}^{(A_{(i)})}&=&
 \frac{1}{2} f_{i}\left(F_{(i)ML} F_{(i)N}\,^L - \frac{1}{4} \, g_{MN} F_{(i)}^2 \right). 
 \eea

After substituting the anzatz, we get the following EOMs  \cite{Arefeva:2022avn, Arefeva:2020vae}:
\begin{gather}
  \begin{split}
    \varphi'' &+ \varphi' \left( \cfrac{g'}{g} + \cfrac{3 \fb'}{2 \fb} -
      \cfrac{\nu + 2}{\nu z} + c_B z \right)
    + \left( \cfrac{z}{L} \right)^2 \cfrac{\partial f_1}{\partial
      \varphi} \ \cfrac{(A_t')^2}{2 \fb g} - \\
    &- \left( \cfrac{L}{z} \right)^{2-\frac{4}{\nu}}
    \cfrac{\partial f_2}{\partial \varphi} \ \cfrac{q^2 \ e^{-c_Bz^2}}{2
      \fb g} \
    - \left( \cfrac{z}{L} \right)^{\frac{2}{\nu}} \cfrac{\partial
      f_B}{\partial \varphi} \ \cfrac{q_B^2}{2 \fb g} \
    - \left( \cfrac{L}{z} \right)^2 \cfrac{\fb}{g} \ \cfrac{\partial
      {\cal V}}{\partial \varphi} = 0,
  \end{split}\label{eq:2.05} \\
  A_t'' + A_t' \left( \cfrac{\fb'}{2 \fb} + \cfrac{f_1'}{f_1} +
    \cfrac{\nu - 2}{\nu z} + c_B z \right) = 0, \label{eq:2.06} \\
  g'' + g' \left(\cfrac{3 \fb'}{2 \fb} - \cfrac{\nu + 2}{\nu z} + c_B
    z \right)
  - \left( \cfrac{z}{L} \right)^2 \cfrac{f_1 (A_t')^2}{\fb}
  - \left( \cfrac{z}{L} \right)^{\frac{2}{\nu}} \cfrac{q_B^2 \
    f_B}{\fb} = 0, \label{eq:2.07} \\
  \fb'' - \cfrac{3 (\fb')^2}{2 \fb} + \cfrac{2 \fb'}{z}
  - \cfrac{4 \fb}{3 \nu z^2} \left( \cfrac{\nu - 1}{\nu} 
    + \left( 1 - \cfrac{3 \nu}{2} \right) c_B z^2
    - \cfrac{\nu c_B^2 z^4}{2} \right)
  + \cfrac{\fb \, (\varphi')^2}{3} = 0, \label{eq:2.08} \\
  2  g' \ \cfrac{\nu - 1}{\nu}
  + 3  g \ \cfrac{\nu - 1}{\nu} \left(
    \cfrac{\fb'}{\fb} - \cfrac{4 \left( \nu + 1 \right)}{3 \nu z}
    + \cfrac{2 c_B z}{3} \right) + \left( \cfrac{L}{z}
  \right)^{1-\frac{4}{\nu}} \cfrac{L \, q^2 \, 
    e^{-c_Bz^2} f_2}{\fb} = 0, \label{eq:2.09} \\
  \begin{split}
    2 g' \left( 1 - \cfrac{1}{\nu} + c_B z^2 \right) 
    &+ 3 g \left[ \Big( 1 - \cfrac{1}{\nu} + c_B z^2 \Big) 
      \left(
        \cfrac{\fb'}{\fb} - \cfrac{4}{3 \nu z} + \cfrac{2 c_B z}{3}
      \right)
      - \cfrac{4 \left( \nu - 1 \right)}{3 \nu z} \right] + \\
    &+ \left( \cfrac{L}{z} \right)^{1-\frac{4}{\nu}}
    \cfrac{L\, q^2 \, e^{-c_Bz^2}  \, f_2}{\fb}
    - \left( \cfrac{z}{L} \right)^{1+\frac{2}{\nu}}
    \cfrac{L \,q_B^2 f_B }{\fb} = 0, 
  \end{split}\label{eq:new} \\
  \begin{split}
    \cfrac{\fb''}{\fb} &+ \cfrac{(\fb')^2}{2 \fb^2}
    + \cfrac{3 \fb'}{\fb} \left( \cfrac{g'}{2 g}
      - \cfrac{\nu + 1}{\nu z}
      + \cfrac{2 c_B z}{3} \right)
    - \cfrac{g'}{3 z g}  \left( 5 + \cfrac{4}{\nu} - 3 c_B z^2
    \right) + \\
    &+ \cfrac{8}{3 z^2} \left( 1 + \cfrac{3}{2 \nu} + \cfrac{1}{2
        \nu^2} \right) 
    - \cfrac{4 c_B}{3} \left( 1 + \cfrac{3}{2 \nu} - \cfrac{c_B
        z^2}{2} \right)
    + \cfrac{g''}{3 g} + \cfrac{2}{3} \left( \cfrac{L}{z} \right)^2
    \cfrac{\fb {\cal V}}{g} = 0.
  \end{split}\label{eq:2.10}
\end{gather}


Turning off the external magnetic field, i.e. putting $c_B = q_B = f_B
= 0$ into \eqref{eq:2.05}--\eqref{eq:2.10}, we get the EOMs from
\cite{Arefeva:2020byn, Arefeva:2018hyo}. Excluding special anisotropy,
i.e. putting $\nu = 1$ and $f_2 = 0$, we get the expressions that
fully coincide with the EOMs from \cite{Li:2017tdz, Yang:2015aia}. Thus
\eqref{eq:2.05}--\eqref{eq:2.10} are universal anisotropic EOMs, suitable for different warp-factors $\fb(z)$
appropriate both for heavy and light quarks models and their modifications. 
To solve the EOMs, We utilize the general form of the boundary conditions:
\bea
  A_t(0) = \mu, \quad A_t(z_h) = 0, \label{eq:2.11} \quad g(0) = 1, \quad g(z_h) = 0, \label{eq:2.12} \quad
  \varphi(z_0) = 0\, , \label{eq:2.13}
\eea
where $z_0 = 0$ corresponds to the choice made in \cite{Li:2017tdz} and $z_0 = z_h$ to that of
\cite{Arefeva:2018hyo}. The choice of the boundary condition for the
scalar field was discussed in \cite{Arefeva:2020byn, Slepov:2021gvl}.

Let us make some notes on the main parameters of the metric
\eqref{eq:2.03} and EOMs. The difference between ``heavy quarks'' and ``light 
quarks'' cases lies in the form of the scale factor ${\cA}(z)$ in the warp-factor. For the heavy
quarks model we use the warp-factor ${\cA}(z)=-c\,z^2/4-(p -c_B q_B) z^4$ that reproduce the magnetic catalysis effect and the same parameters as in \cite{Arefeva:2023jjh,Slepov:2024vjt}.  The simpler choice of the warp-factor for heavy quarks was considered in \cite{Andreev:2006ct,Yang:2015aia,Arefeva:2018hyo}.
To get the ``light quarks'' case we follow 
\cite{Li:2017tdz} and assume ${\cA}(z) = - \, a \ln (b z^2 + 1)$ where the parameters $a = 4.046$ and  $b = 0.01613$ GeV${}^2$ are fitting with experimental data.

The solution for light quarks model:

\be
  g = e^{c_B z^2} \left[ 1 - \cfrac{I_1(z)}{I_1(z_h)}
    + \cfrac{\mu^2 \, (2 c - c_B) \, I_2(z)}{L^2 \left( 1 -
        e^{\left(2c-c_B\right)z_h^2/2} \right)^2} \left( 1 -
      \cfrac{I_1(z)}{I_1(z_h)} \, \cfrac{I_2(z_h)}{I_2(z)} \right)
  \right], \label{eq:2.20} 
\ee
\be
    I_1(z) = \int_0^{z} \left(1 + b \xi^2 \right)^{3a} e^{- 3 c_B
      \xi^2/2} \, \xi^{1+\frac{2}{\nu}} \, d \xi, ~ I_2(z) = \int_0^{z} \left(1 + b \xi^2 \right)^{3a}
  e^{\left(c-2c_B\right)\xi^2} \, \xi^{1+\frac{2}{\nu}} \, d
  \xi, 
\ee
\bea 
  A_t = \mu \cfrac{e^{\left(2c-c_B\right)z^2/2} -
      e^{\left(2c-c_B\right)z_h^2/2}}{1 -
      e^{\left(2c-c_B\right)z_h^2/2}}, \quad  
  f_B = - \, 2 \left( \cfrac{z}{L} \right)^{-2/\nu} e^{-cz^2/2} g
  \left( \cfrac{3 c z}{2} + \cfrac{2}{\nu z} - c_B z - \cfrac{g'}{g}
  \right), \label{eq:2.22} \\
  f_2 = 2 \left( \cfrac{z}{L} \right)^{2-4/\nu} \,
  \cfrac{e^{c_B z^2}(\nu - 1)}{ \nu^2 z^2 (1 + b z^2)^{2a}} \,
    \left( \big( 2 + 2 \nu - \nu c_B z^2 + \cfrac{6 a b \nu z^2}{1 + b
      z^2} \big) g - g' \nu z \right),
       \label{eq:2.23l} \\
  \varphi = \int_{z_0}^z \sqrt{ \cfrac{4(\nu - 1)}{\nu^2 \xi^2}
    - 2 c_B \left( 3 - \cfrac{2}{\nu} \right) - 2 c_B^2 \xi^2
    + \cfrac{12 a b}{1 + b \xi^2} \left( 1 + 2 \, \cfrac{1 + a b
        \xi^2}{1 + b \xi^2} \right) } \, d \xi, \label{eq:2.24l} \\V(z) = - \cfrac{(1 + b z^2)^{2a} \ z}{2 L^2} \nn \\
 \times \left[ 2 \left\{ 2 \, \cfrac{ (1 + \nu) (1 + 2 \nu)
          + \bigl( 2 + (2 + 3a ) (3 + 2 \nu) \nu \bigr) b z^2
          + (1 + \nu + 3 a \nu) (1 + 2\nu + 6 a \nu) b^2 z^4}{(1 + b
          z^2)^2 \nu^2 z^2} \right.  \right. \nn \\
\qquad \left. - \left. c_B \left( 2 + \cfrac{3}{\nu}
          + \cfrac{12 a b z^2}{1 + b z^2} \right) + c_B^2 z^2
      \right\} g \, z
      - \left( 5 + 3 \left( \cfrac{6 a b}{1 + b z^2} - c_B \right)
        z^2 + \cfrac{4}{\nu} \right) g' + g'' z \right].
\eea
In our numerical calculations we set $q=q_B=1$ and vary $c_B$.
The solutions for the heavy quarks model and for the modified light quarks model with ${\cal A}(z)=d\ln(1+\tilde{a} z^2)+d\ln(1+\tilde{b} z^4)$ \cite{Chen:2024mmd} have a similar structure. For the modified light quarks model, we consider the case $N_f=2+1$ with the corresponding parameters from \cite{Chen:2024mmd}.

The temperature, entropy density and free energy are given by:
\begin{gather}
     T = \cfrac{|g'(z)|}{4 \pi} \, \Bigl|_{z=z_h}, ~~~ s = \frac{\sqrt{\fg_{xx}(z)\fg_{y_1 y_1}(z)\fg_{y_2 y_2}(z)}}{4}\, \Bigl|_{z=z_h}, ~~~
      F  =  \int_{z_h}^{z_{h_2}} s(\widetilde{z_h}) \, T'(\widetilde{z_h})
      d\widetilde{z_h}.
    \end{gather}

Using these formulas, we can describe first-order phase transitions in holographic models.

\section{Running coupling and beta-function}

The holographic coupling constant $\alpha$ is its dependence on the dilaton field, and it is defined as \cite{Gursoy:2007cb,Gursoy:2007er,Pirner:2009gr}
\be\label{lambda-phi}
\alpha(z)=e^{\varphi(z)} \,.
\ee

Note that in the holographic approach (gauge/gravity duality) $\alpha$ is the 't Hooft coupling constant, defined by the Yang-Mills coupling $g_{YM}$ and the number of colors $N_c$ (the rank of the gauge group), i.e. $\alpha=g_{YM}^2\, N_c$.
The dilaton field $\varphi$ itself depends on the chosen boundary condition. We denote the dilaton with the zero boundary condition at zero holographic coordinate as $\varphi=\varphi_0(z)$, i.e.
\be
\varphi_0(z)\Big|_{z=0}=0.\ee
In general, the dilaton with the zero boundary condition at the holographic coordinate $z=z_0$ is denoted as
$\varphi_{z_0}(z)$. These two solutions are related by a simple relation
\be
\varphi_{z_0}(z)=\varphi_{0}(z)-\varphi_{0}(z_0),\ee
that gives
\be
\alpha_{z_0}(z)=\alpha_0(z)\,\fG (z_0), \quad \alpha_0(z)=e^{\varphi_{0}(z)},\quad \fG (z_0)=e^{-\varphi_{0}(z_0)}.\ee
To obtain the dependence of the running coupling on thermodynamic quantities such as $T$ and $\mu$, one can relate $z_0$ to $z_h$, i.e. take $z_0=\fz(z_h)$, where $\fz(z_h)$ is a given function of $z_h$, and get 
\be
\alpha_{\fz}(z;T,\mu)=\alpha_0(z)\,\fG (T,\mu),\quad\mbox{where}\quad\fG (T,\mu)= e^{-\varphi_{0}(\fz(z_h))}.
\ee
We choose
$\fz_{LQ}(z_h)=0.1+10\exp(-z_h/4)$ for the light quarks model and $\fz_{HQ}(z_h)=0.1+\exp(-z_h/4)$ for the heavy quarks model.

Different choices of the boundary conditions have phenomenological consequences. The string tension $\sigma$ between quarks in the hadronic phase strongly depends on this choice. We choose the boundary conditions \cite{Slepov:2021gvl,Arefeva:2020byn} to reproduce the temperature dependence $\sigma=\sigma(T)$ at $\mu=0$ obtained in lattice calculations \cite{Cardoso:2011hh}.

\begin{figure}[t!]
 \centering
  \includegraphics[scale=0.5]{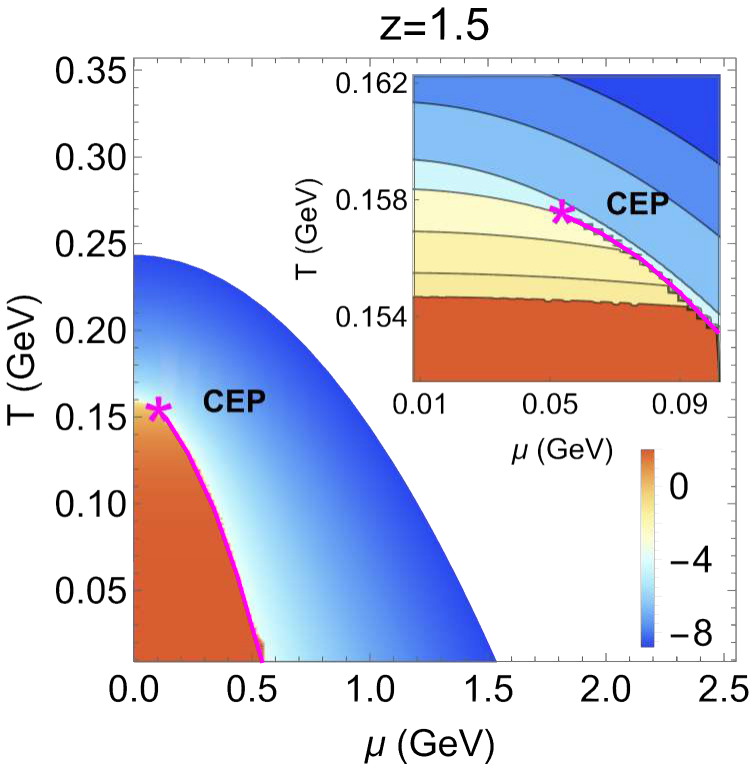} \qquad 
 \includegraphics[scale=0.28]{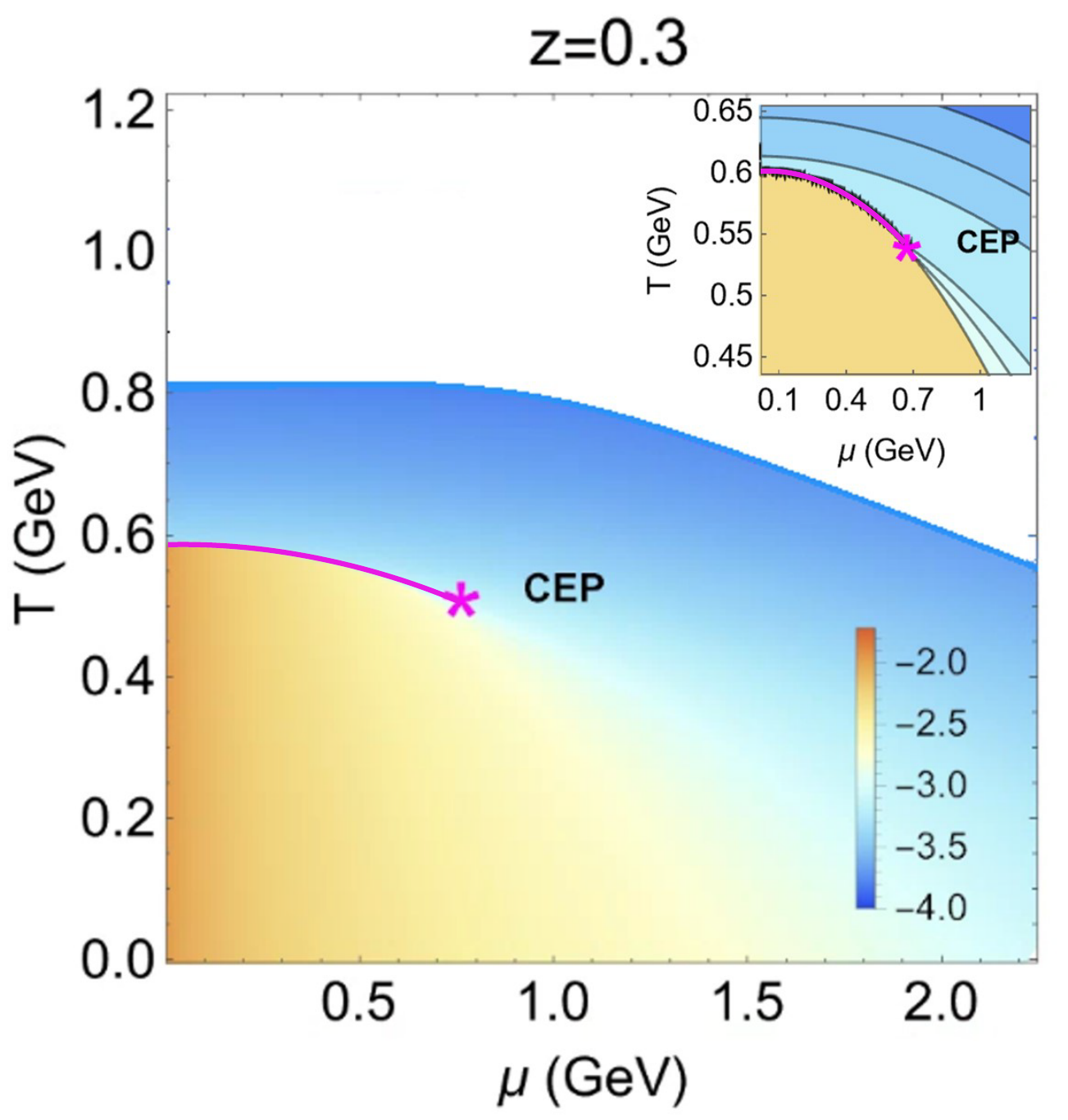}\\
  \hspace{100pt}A\hspace{200pt}B
 \caption{The density plots of $\log \alpha(z;\mu,T)$  with associated boundary condition:
 $\log \alpha_{\fz_{_{LQ}}}(z;\mu,T)$ with $z_0=\fz_{LQ}(z_h)$ (A) for light quarks at energy scale $z=1.5$ and 
 $\log \alpha_{\fz_{_{HQ}}}(z;\mu,T)$ with $z_0=\fz_{HQ}(z_h)$ (B) for heavy quarks at energy scale  $z=0.3$   with zoom areas around CEP's denoted by  magenta stars; $[z]^{-1} =$ GeV.
}
 \label{Fig:logLH}
\end{figure}

We study the dependence of the running coupling on the energy scale specified by the holographic coordinate $z$ and on the thermodynamic parameters $T$ and $\mu$. The plots in Fig.\,\ref{Fig:logLH} show that the running coupling constants
$\alpha_{\fz}(z;T,\mu)$ exhibit the phase transition structure shown in Fig.\,\ref{Fig:PD-LH-HQ-paint},
and the qualitative dependence of the running coupling on $(T,\mu)$ does not depend on the form of the function $\fz$ (if
$\fz$ is not a constant).
Thus, studying the scattering amplitudes of particles interacting via QCD can provide information about the first-order phase transition in QCD with light or heavy quarks.

Scattering amplitudes of particles formed in heavy ion collisions and interacting with particles of the strong interactions sector significantly depend on the running QCD coupling constants.
Typical behavior of the running coupling $\alpha$ (in fact, of $\log\alpha$) predicted by holographic models at a fixed energy scale and different temperatures and chemical potentials is presented in Fig.\,\ref{Fig:logLH} for light and heavy quarks. A distinctive feature of these diagrams is the coupling constant jumps along the first-order phase transition lines. These jumps disappear at CEP marked with magenta stars in Fig.\,\ref{Fig:logLH}.

 The holographic RG flow is described in terms of a gravitational model coupled to a dilaton field \cite{Gursoy:2007cb, Gursoy:2007er}.
In this approach, the RG flow has a geometric description and is dual to a gravitational solution with specific asymptotics, so that the holographic coordinate $z$ corresponds to the energy scale of the gauge theory.

In QFT, the coupling constant can be found as a solution to the RG equation, which is governed by the beta-function.
The beta-function encodes the dependence of coupling constant $\alpha$ on the energy scale of the physical system and is defined as
\be
\beta_{QFT}(\alpha)=\frac {\partial \alpha(\Lambda)}{\partial \ln(\Lambda )}~,
\ee 
here $\alpha=\alpha(\Lambda)$ is the running coupling and  $\Lambda$ denotes the energy scale in QFT  and related with the holographic coordinate $z$ via $z\sim \frac{1}{\Lambda}$ \cite{Casalderrey-Solana:2011dxg}. The holographic $\beta$-function is defined  by \cite{Gursoy:2007cb,He:2010ye}

 \be \label{beta-z}
\beta(\alpha)= \,\frac{\partial \alpha} {\partial \, ln B}\,,
 \ee
where $\alpha(z)=e^{\varphi(z)}$, and $B(z)=e^{{\cal A}(z)}/z$ plays the role of  the energy scale in QFT and  specifies the warp-factor in the holographic metric. 
The holographic $\beta$-function allows us to study theories that are close to the specific chosen one. These theories  have the same dilaton potential but  differ in warp-factors, i.e. are described by various metrics. This is important to study the stability of the theory, in particular,  under changing  of boundary conditions. To study the holographic RG flow for given potential, in our case the potential reconstructed by the phenomenological accepted model, one introduces the dynamical variable ${\cal X}={\cal X}(\varphi)$ that satisfies  the holographic RG flow equation. In the case of non-zero temperature and chemical potential the RG flow is given  by the system of equations \cite{Arefeva:2018hyo}.

\begin{figure}[t!]
  \centering
  \includegraphics[scale=0.3]{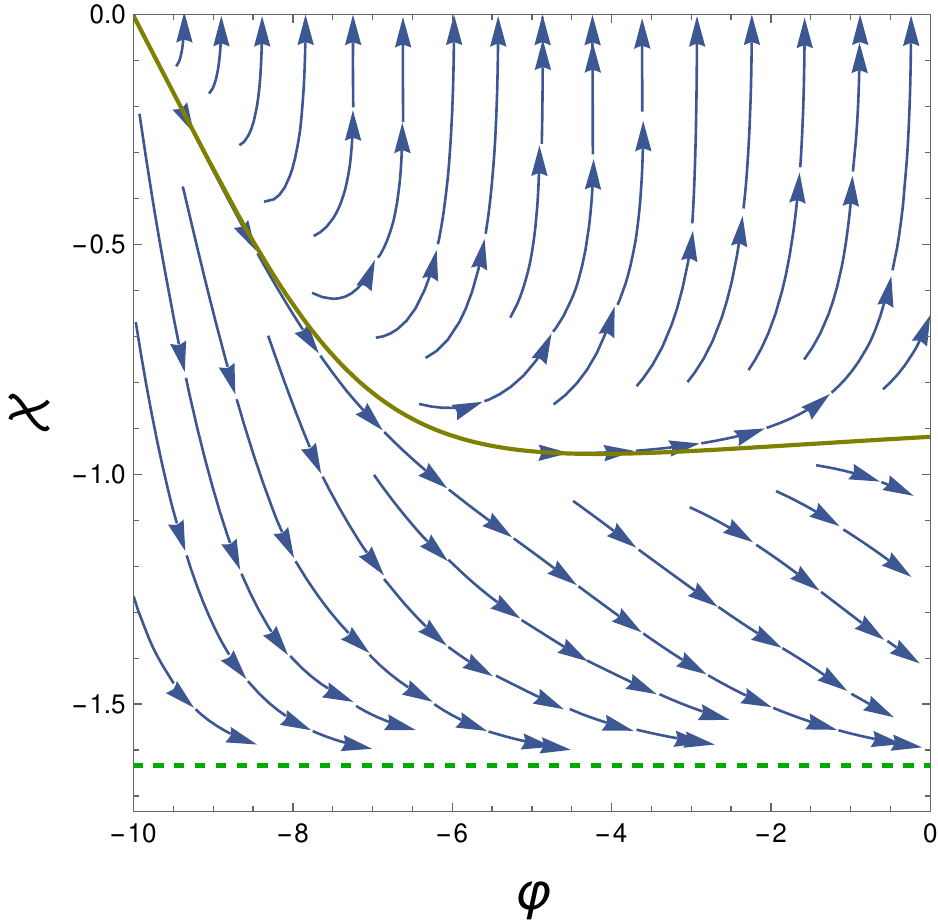}\quad
\includegraphics[scale=0.3]{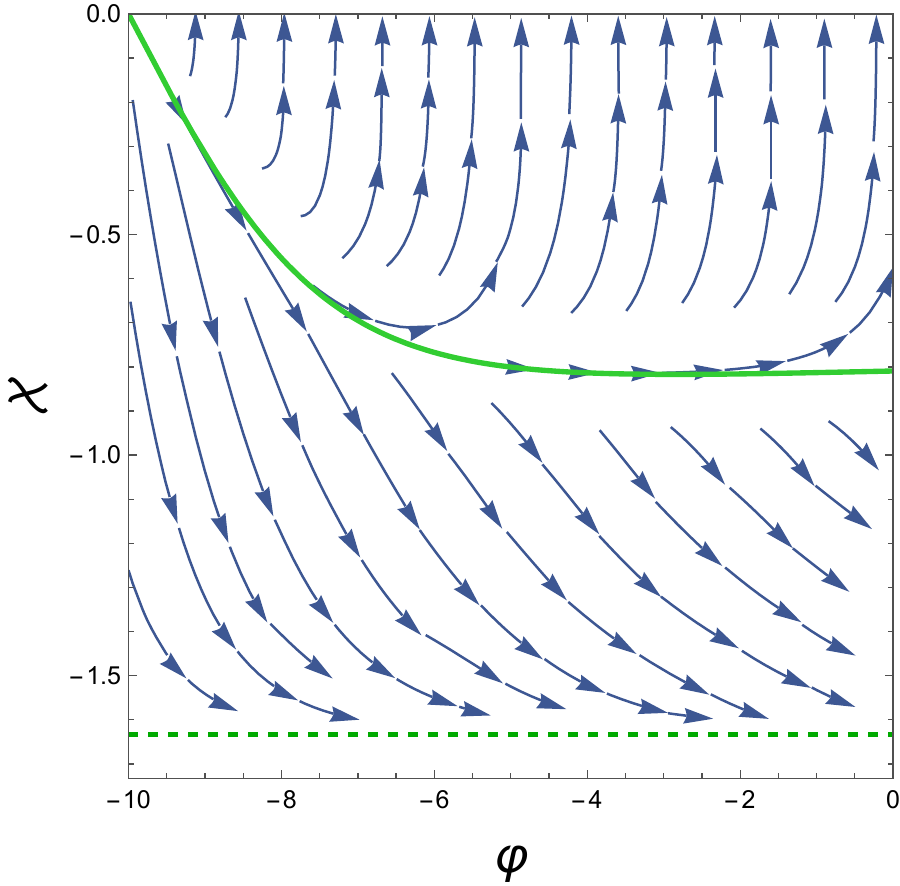}\quad
\includegraphics[scale=0.48]{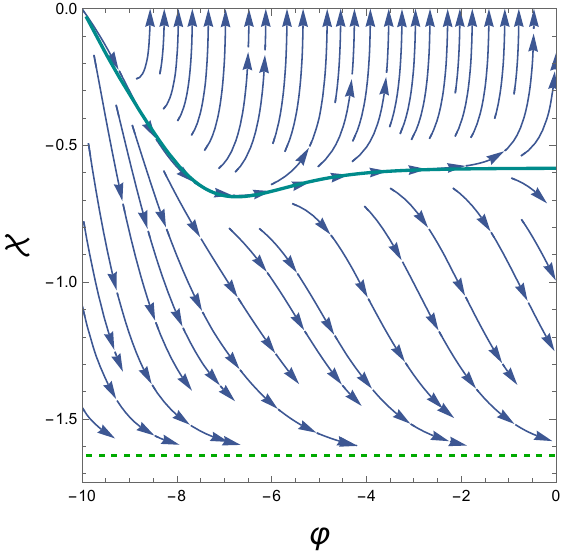}\\
A \hspace{100pt} B\hspace{100pt} C
 \caption{RG flows for the heavy quarks (A), light quarks (B) and modified light quarks (C) models  in isotropic background with $T=0$ and $\mu=0$ corresponding to $\cV(\varphi)$ with boundary condition $\varphi(0)=-10$. The green dashed lines represent $\cX=- \sqrt{8/3}$ fixed (attractor) line. The olive, green and cyan lines show the function $\cX(\varphi).$
}
 \label{Fig:logLHM}
\end{figure}

Let us consider zero temperature and zero chemical potential case. One  defines a new dynamical variable \cite{ Gursoy:2007cb, Gursoy:2007er}
\be \label{X-z}
X(z)=\frac{\varphi' B}{3 B'},\qquad 
X(z)=\cX(\varphi(z)).\ee
Following from EOMs \eqref{eq:2.05}--\eqref{eq:2.10}, the function $\cX(\varphi)$
 satisfies the equation
 \bea\label{cXphi}
\frac{d\cX}{d\varphi}&=&-\frac{4}{3} \left(1-\frac{3 }{8}\cX^2\right) \left(1+\frac{1}{\cX}\frac{\partial_{\varphi}\cV(\varphi)}{ \cV(\varphi)}\right).
\eea 
One calls this equation the RG flow equation \cite{Gursoy:2007cb, Gursoy:2007er}. Fig. \ref{Fig:logLHM} shows  the RG flows for the heavy quarks (A), light quarks (B) and modified light quarks (C)
models in isotropic background with $T = 0$ and $\mu = 0$ corresponding to $\cal V(\varphi)$ with boundary
condition $\varphi(0)= -10$. The green, olive and cyan lines correspond to the exact solution in the corresponding holographic models.

\begin{figure}[t!]
  \centering
\includegraphics[scale=0.45]{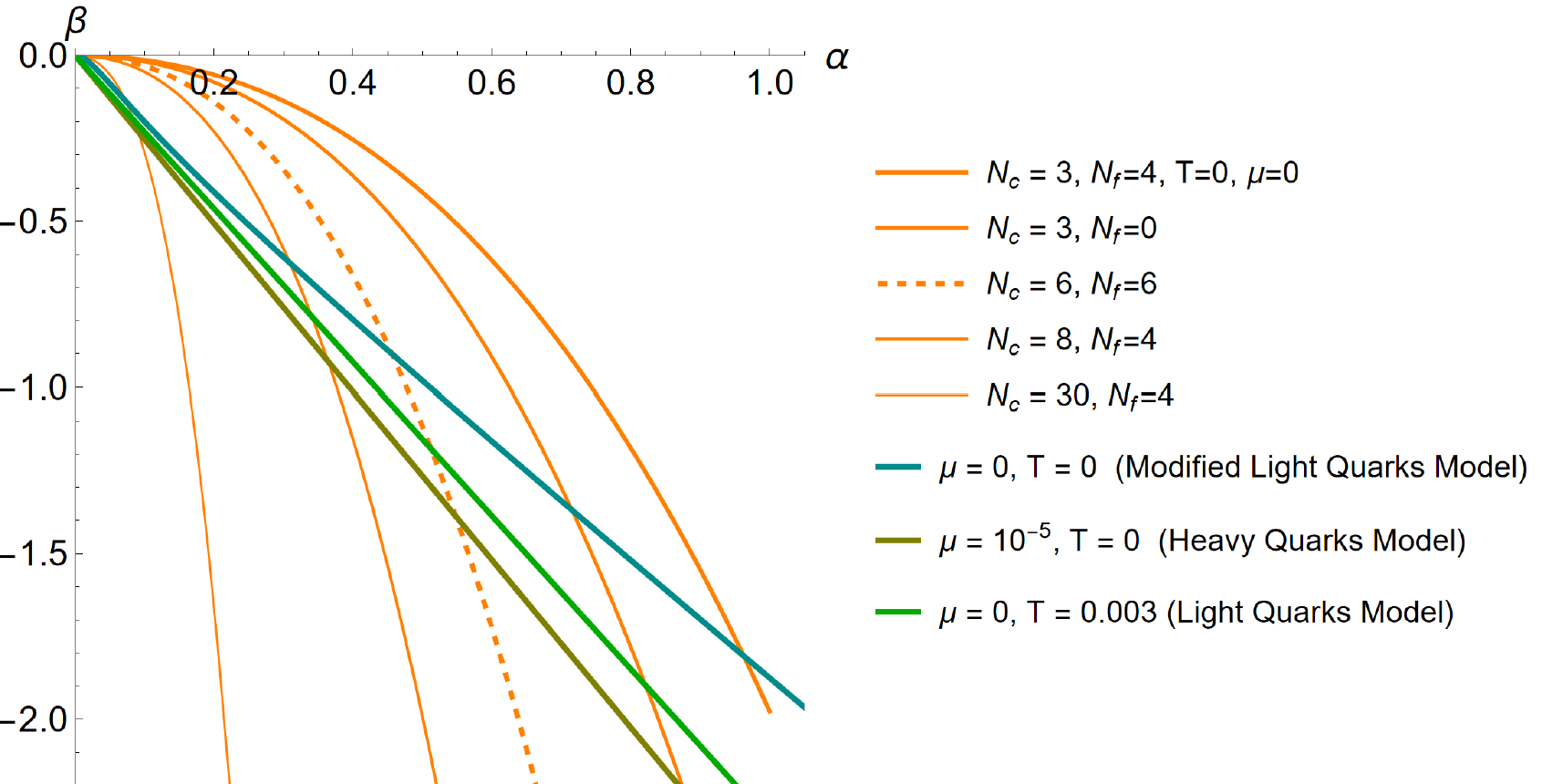}
\caption{Beta-function $\beta(\alpha)$ for QCD at 2-loop level for $T=0$, $\mu=0$ at different $N_c$ and $N_f$ in orange lines, and holographic $\beta$-function for heavy quarks model $\mu=10^{-5}$, $T=0$ (olive); light quarks model at $\mu=0$, $T=0.003$ (green) and  modified light quarks model at $\mu=0$, $T=0$ (cyan) $[\mu]=[T]=$ GeV.
} \label{Fig:beta-lattice-LQ1}
\end{figure}

The QCD $\beta$-function at 2-loop order has the following form
 \be \label{beta-perturb}
\beta(\alpha)=-b_0 \, \alpha^{2} - b_1 \, \alpha^3,
\ee
 $$b_0=\frac{1}{2\pi}\left(\frac{11}{3}N_c - \frac{2}{3} N_f \right),\qquad b_1=\frac{1}{8\pi^2}\left( \frac{34}{3}N_c^2-\left(\frac{13}{3}N_c-\frac{1}{N_c}\right)N_f\right),$$ 
where $N_c$ is number of colors and $N_f$ is number of flavors. The 3-, 4- and 5-loop results were obtained in \cite{Tarasov:1980au, vanRitbergen:1997va, Baikov:2016tgj}. The $\beta$-function for QCD at the 2-loop level for $T=0$, $\mu=0$, at different $N_c$ and $N_f$ is shown in orange. The holographic $\beta$-function for light quarks at $\mu=0$, $T=0.003$ (green), modified light quarks at $\mu=0$, $T=0$ (cyan) and for heavy quarks at $\mu=10^{-5}$, $T=0$ (olive) are plotted in Fig.\,\ref{Fig:beta-lattice-LQ1}. The $\beta$-function produced via holography is negative and monotonically decreases with increasing coupling constant $\alpha$, agreeing reasonably well with the QCD $\beta$-function obtained using perturbative calculations. Note that the function $\beta(\alpha)$ depends on the boundary condition for dilaton field \cite{He:2010ye}, but the qualitative result remains unchanged.

\section{Summary and outlook}
We have considered the running coupling constant $\alpha$ in holographic models supported by the Einstein-dilaton-Maxwell action for heavy, light, and modified light quarks. We found that $\alpha$ depends significantly on the quark mass, chemical potential, and temperature. At first-order phase transitions, $\alpha$ jumps, and the size of the jumps depends on temperature and chemical potential. For heavy quarks, these jumps depend more sharply on the thermodynamic parameters. For both light and heavy quarks, the jumps grow as the energy scale decreases. We also obtained the RG flow for these holographic models (heavy quarks, light quarks and modified light quarks models) and investigated the dependence of the $\beta$-function on $\alpha$.

The beta-function and running coupling were calculated for light and heavy quarks in holographic models with zero and nonzero magnetic field in \cite{Arefeva:2024xmg,Arefeva:2025xtz,Arefeva:2025okg,Arefeva:2024vom}. A natural extension is to account for spatial anisotropy, which we leave for future work. It would also be interesting to study the coupling constant and the beta-function in realistic anisotropic holographic models that include both light and heavy quarks.

\section*{Acknowledgements}
The author is grateful to the organizers of the conference ``QCD at the Extremes 2026'' for the opportunity to present this talk, and especially to A.L. Kataev for the kind invitation.  The author would like to thank I.Ya. Aref’eva, A. Hajilou, K. Rannu, M. Usova and A. Nikolaev for valuable and useful discussions.

\bibliographystyle{QCDEX2026}
\bibliography{QCDEX2026}

\end{document}